\documentclass[letterpaper,journal]{IEEEtran}
\usepackage{amsmath,amsfonts,amssymb}
\usepackage{algorithmic}
\usepackage{algorithm}
\usepackage{array}
\usepackage{cite}
\usepackage{textcomp}
\usepackage{stfloats}
\usepackage{url}
\usepackage{verbatim}
\usepackage{graphicx}
\usepackage{bm}
\usepackage{xcolor}
\usepackage{microtype}
\usepackage{caption}
\usepackage{subcaption}

\usepackage{setspace}
\usepackage{booktabs}
\usepackage{array}
\usepackage{float}
\usepackage{multirow}
\usepackage{tabularx}
\usepackage{makecell}
\newtheorem{proposition}{\underline{Proposition}}

\allowdisplaybreaks
\begin{document}
	
	\title{Foldable Reconfigurable Intelligent Surface for Full-Space Beamforming}
	
	\author{
		{Ye Yuan, \textit{Graduate Student Member, IEEE}, and Shuowen Zhang, \textit{Senior Member, IEEE}}
		
		\vspace{-0cm}
		
		\thanks{The authors are with the Department of Electrical
			and Electronic Engineering, The Hong Kong Polytechnic
			University, Hong Kong SAR, China
			(e-mail: joseph.yuan@connect.polyu.hk;
			shuowen.zhang@polyu.edu.hk).
			(Corresponding author: Shuowen Zhang)}
	}

	\maketitle
	
	\begin{abstract}
		Conventional reconfigurable intelligent surfaces (RIS) are predominantly planar, which limits their spatial degrees of freedom and beamforming adaptability in three-dimensional (3D) environments. To overcome this geometric constraint, this letter proposes a \emph{foldable RIS} comprising two planar panels connected by a mechanical hinge. The resulting \emph{folding angle} provides an additional continuous control variable alongside the electronic phase shifts, enabling multiple spatial configurations within a unified structure. We establish a general quasi-static block-fading channel model and formulate an achievable-rate maximization problem by jointly optimizing the folding angle and scattering coefficients. An efficient solution is developed by combining optimal phase alignment with a search over the folding angle. Under a geometric line-of-sight (LoS) channel model, a far-field performance analysis separates the coherent combining factor from the geometry-dependent gain. Since the planar RIS is a special case of the foldable RIS with $\alpha=\pi$, the optimized foldable RIS is guaranteed to perform no worse for any finite array size and typically achieves a higher channel gain through panel reorientation. Numerical results corroborate the analytical findings and demonstrate the achievable-rate gains of the proposed architecture. \looseness=-1
	\end{abstract}
	
	\begin{IEEEkeywords}
		Reconfigurable intelligent surfaces (RIS), foldable RIS, mechanical reconfiguration, folding angle, far-field analysis.
	\end{IEEEkeywords}
	
	\section{Introduction}
	
	Reconfigurable intelligent surfaces (RIS) have emerged as a promising technology for future sixth-generation (6G) wireless networks by enabling programmable control over the wireless propagation environment \cite{Wu2021Intelligent, Zhang2020Capacity}. Most existing studies consider a two-dimensional (2D) planar RIS, where wavefront shaping is achieved through electronic control of the scattering coefficients \cite{9437234, 9754364, 9870072, 9362274, 9715145, Shen2022Modeling, 11463986, 9913356, yuan2025diagonalirsaidedofdm, 11054049, YuanGlobecom2026, 11143327}. Nevertheless, its fixed planar geometry restricts the spatial degrees of freedom and confines effective beam steering largely to the front half-space, making it difficult to flexibly serve communication terminals distributed in complex three-dimensional (3D) spaces.

	Several advanced RIS architectures have been investigated to improve spatial coverage and beamforming flexibility. Simultaneously transmitting and reflecting RIS (STAR-RIS), also known as intelligent omni-surface (IOS), extends coverage to both sides of the surface \cite{9437234, 9754364, 9870072}. Distributed RIS systems create cooperative reflected paths using multiple planar RISs \cite{9362274, 9715145}, while beyond-diagonal RIS (BD-RIS) introduces inter-element connections and non-diagonal scattering matrices for more versatile wave manipulation \cite{Shen2022Modeling, 11463986, 9913356, yuan2025diagonalirsaidedofdm, 11054049, YuanGlobecom2026, 11143327}. Nevertheless, their physical apertures generally remain \emph{planar} or require multiple independently controlled surfaces, motivating an RIS architecture whose geometry itself can be reconfigured.
	
\begin{figure}[t]
		\centering
		\includegraphics[width=0.42\textwidth]{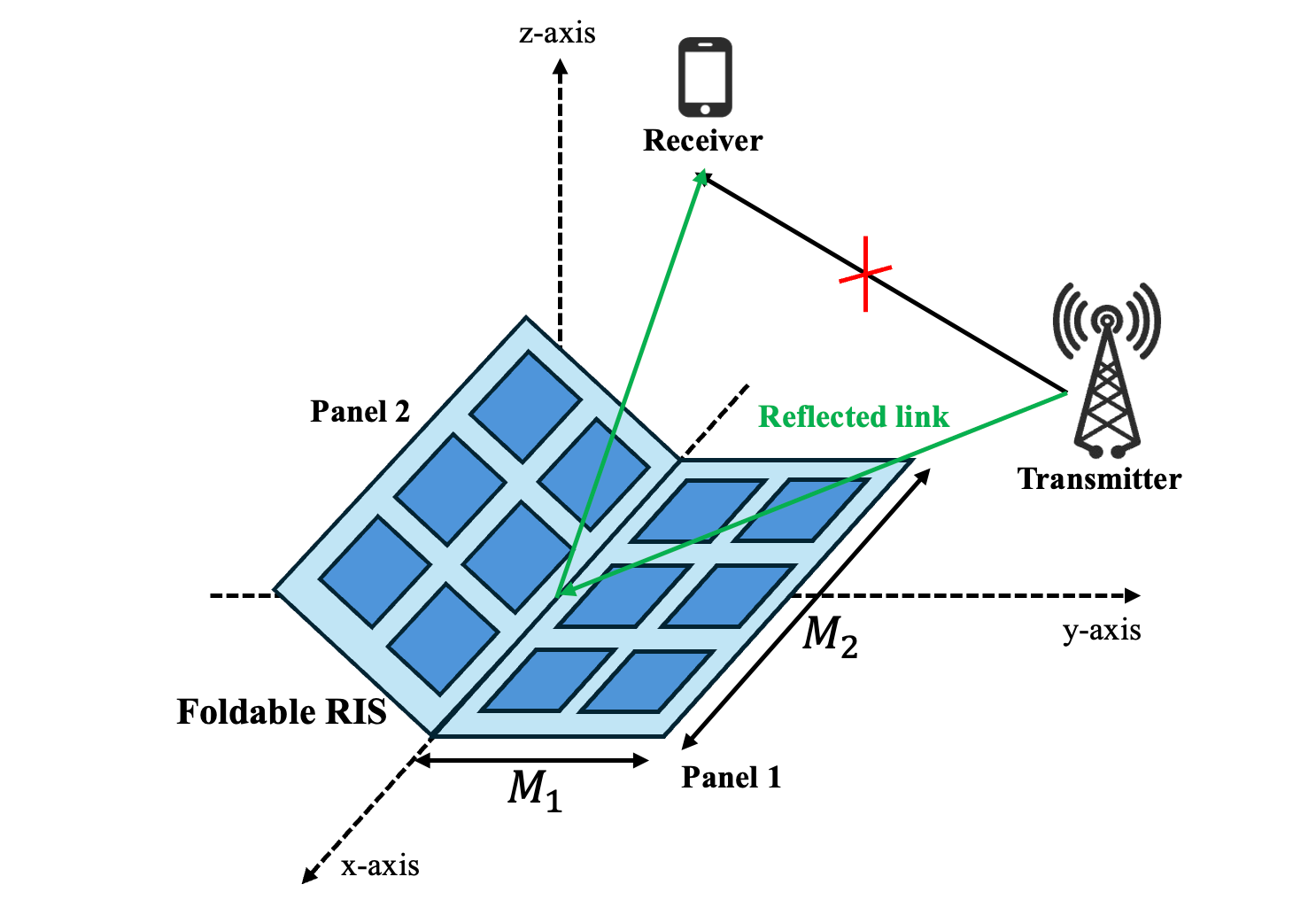}
		\caption{Illustration of the proposed foldable RIS aided communication system.}
		\label{system_model}
		\vspace{-0.4cm}
	\end{figure}

	In this letter, we propose a \emph{foldable RIS} architecture, as illustrated in Fig.~\ref{system_model}, consisting of two planar panels connected by a mechanical hinge. The folding angle $\alpha$ is introduced as a continuous control variable in addition to the phase shifts, allowing the surface to adapt its 3D geometry to the communication terminals. Specifically, $\alpha=\pi$ corresponds to a conventional planar RIS, $\alpha\in[\alpha_{\min},\pi)$ forms a folded configuration for enhanced beamforming, and $\alpha\in(\pi,2\pi)$ provides full-space coverage functionally similar to hybrid reflection and transmission architectures.
	
	We establish a general quasi-static block-fading channel model and formulate an achievable rate maximization problem for the joint design of the folding angle and phase shifts. An efficient solution is developed by combining optimal phase alignment with a search over the folding angle. By specializing the general model to geometric line-of-sight (LoS) propagation, a far-field performance analysis separates the coherent combining factor from the geometry-dependent gain. Since the planar RIS is included as the special case $\alpha=\pi$, the optimized foldable RIS is guaranteed to perform no worse for any finite array size and typically achieves a higher channel gain by adapting the panel orientation to the terminal geometry. Numerical results corroborate the analytical findings under different system parameters. \looseness=-1
	
	\section{System Model} \label{sec:system_model}
\begin{figure}[t]
		\centering
		\includegraphics[width=0.49\textwidth]{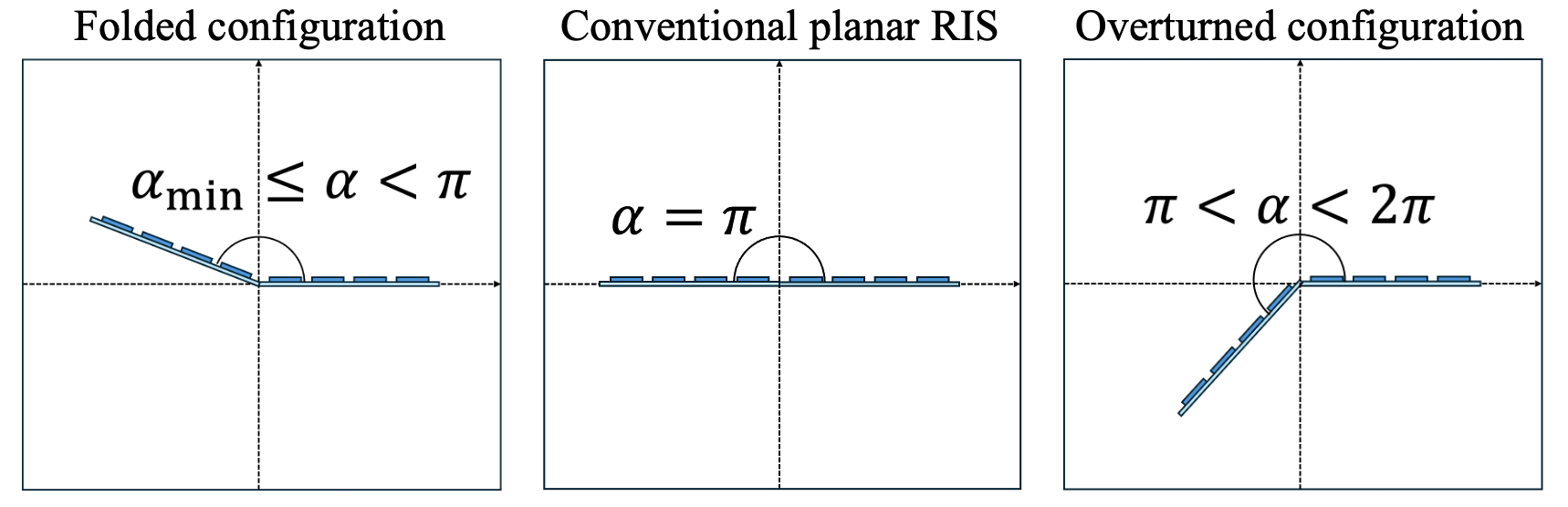}
		\caption{Illustration of different configurations of the proposed foldable RIS with different folding angles $\alpha$.}
		\label{foldable_RIS}
		\vspace{-0.4cm}
	\end{figure}

	This paper proposes a \emph{foldable RIS} architecture which comprises two rectangular panels each with $M_1 \times M_2$ reflecting elements connected by a mechanical hinge, as illustrated in Fig. \ref{system_model}, which yields $N=2M_1M_2$ elements in total. Panel 1 is fixed on the $x$--$y$ plane with normal vector $\bm{n}_1 = [0, 0, 1]^T$, while panel 2 rotates around the hinge with a \emph{folding angle} $\alpha \in [\alpha_{\min}, 2\pi)$, where $0< \alpha_{\min} \leq \pi$ is the minimum mechanically achievable angle. The normal vector of panel 2 is thus $\bm{n}_2 = [\sin\alpha,0,-\cos\alpha]^T$. Different configurations can be flexibly realized by adjusting the angle, including the folded configuration with $\alpha \in [\alpha_{\min}, \pi)$, the conventional planar RIS configuration with $\alpha = \pi$, and the overturned configuration with $\alpha \in (\pi, 2\pi)$, as illustrated in Fig.~\ref{foldable_RIS}. 
	
	Let $d_i$ denote the inter-element spacing among the $M_i$ elements along each side of the panel. The position of each $(m_1,m_2)$-th element on panel $k$ is given by \looseness=-1
	\begin{align}
		\bm{r}_{1,m_1,m_2}
		&= [(m_1-1/2)d_1,(m_2-(M_2+1)/2)d_2,0]^T, \\
		\bm{r}_{2,m_1,m_2}
		&= \bigl[(m_1-1/2)d_1\cos\alpha, (m_2-(M_2+1)/2)d_2, \notag\\
		&\qquad
		(m_1-1/2)d_1\sin\alpha\bigr]^T.
		\label{eq:panel2_pos}
	\end{align}
	
	A single-antenna transmitter and receiver are located at $\bm{q}_\mathrm{t} = [x_\mathrm{t}, y_\mathrm{t},z_\mathrm{t}]^T$ and $\bm{q}_\mathrm{r} = [x_\mathrm{r}, y_\mathrm{r},z_\mathrm{r}]^T$, respectively. We consider quasi-static block-fading channels with the direct link blocked. For a given folding angle $\alpha$, let $h_{\mathrm{t},k,m_1,m_2}(\alpha)$ and $h_{\mathrm{r},k,m_1,m_2}(\alpha)$ denote the transmitter-RIS and RIS-receiver channel coefficients associated with element $(k,m_1,m_2)$, respectively, whose dependence on $\alpha$ captures the propagation response variation caused by panel rotation. The cascaded channel via element $(k,m_1,m_2)$ is
	\begin{equation}
		h_{k,m_1,m_2}(\alpha)=h_{\mathrm{t},k,m_1,m_2}(\alpha)h_{\mathrm{r},k,m_1,m_2}(\alpha).
		\label{eq:general_cascaded_channel}
	\end{equation}
	Under LoS-dominant propagation, the geometric channel parameters can be computed, based on which the angle-dependent cascaded channels are constructed from the known panel geometry without separate training at every candidate angle.
	
	Let $s$ denote the transmitted signal with power $P$, and $e^{j\theta_{k,m_1,m_2}}$ be the unit-modulus scattering coefficient of RIS element $(k,m_1,m_2)$, where $\theta_{k,m_1,m_2} \in [0, 2\pi)$. The received signal is
	\begin{equation}
		y = \left( \sum_{k=1}^{2} \sum_{m_1=1}^{M_1}\sum_{m_2=1}^{M_2} h_{k,m_1,m_2}(\alpha) e^{j\theta_{k,m_1,m_2}} \right) s + \eta,
	\end{equation}
	where $\eta \sim \mathcal{CN}(0, \sigma^2)$ represents circularly symmetric complex Gaussian (CSCG) noise at the receiver, with $\sigma^2$ denoting the average noise power. Note that mechanical RIS prototypes have demonstrated a $90^\circ$ reconfiguration time of approximately $0.35$~s \cite{Jeong2022Mechatronic}. Accordingly, $\alpha$ can be updated on the geometry-coherence timescale. The corresponding SNR is
	\begin{equation}
		\gamma(\boldsymbol{\theta}, \alpha) = \frac{P}{\sigma^2} \left| \sum_{k=1}^{2} \sum_{m_1=1}^{M_1}\sum_{m_2=1}^{M_2} h_{k,m_1,m_2}(\alpha) e^{j\theta_{k,m_1,m_2}} \right|^2,
		\label{eq:snr}
	\end{equation}
	where $\boldsymbol{\theta}=\{\theta_{k,m_1,m_2}\}$ collects all phase shifts. The achievable rate in bits per second per Hertz (bps/Hz) is
	\begin{align}
		R 
		=
		\log_2\left(
		1+
		\gamma(\boldsymbol{\theta}, \alpha)
		\right).
		\label{rate}
	\end{align}

	\section{Problem Formulation and Proposed Solution} \label{sec:proposed_solution}
	
	We maximize the achievable rate by jointly optimizing the phase shifts $\boldsymbol{\theta}$ and folding angle $\alpha$, which is equivalent to
	\begin{align}
		\mbox{(P1)} \quad  \max_{\boldsymbol{\theta}, \alpha} \quad  & \gamma(\boldsymbol{\theta}, \alpha) \\
		\mathrm{s.t.} \quad
		& \alpha \in [\alpha_{\min}, 2\pi), \\
		& \theta_{k,m_1,m_2} \in [0, 2\pi), \ \forall k,m_1,m_2.
		\label{eq:problem}
	\end{align}
	(P1) is non-convex over $\alpha$ and couples the mechanical configuration with the phase shifts.
	To solve (P1), we propose an alternating optimization (AO) approach that iteratively optimizes one set of variables while keeping the other fixed.
	
	\subsubsection{Phase Shift Optimization}
	For a fixed folding angle $\alpha$, the optimal phase shifts are derived by phase alignment:
	\begin{equation}
		\theta_{k,m_1,m_2}^*(\alpha) = -\arg\left( h_{k,m_1,m_2}(\alpha) \right).
		\label{eq:opt_phase}
	\end{equation}
	Substituting \eqref{eq:opt_phase} into the objective function simplifies it to:
	\begin{equation}
		\gamma(\alpha)
		=
		\frac{P}{\sigma^2}
		\left(
		\sum_{k=1}^{2}
		\sum_{m_1=1}^{M_1}
		\sum_{m_2=1}^{M_2}
		|h_{k,m_1,m_2}(\alpha)|
		\right)^2.
		\label{eq:f_alpha}
	\end{equation}
	
	\subsubsection{Folding Angle Optimization}
	With optimal phase shifts, (P1) reduces to one-dimensional optimization:
	\begin{equation}
		\alpha^* = \arg\max_{\alpha \in [\alpha_{\min},2\pi)} \gamma(\alpha).
		\label{eq:alpha_opt}
	\end{equation}
	The sub-problem remains non-convex and challenging to solve. We therefore adopt a global search approach:
	\begin{equation}
		\alpha_B^* = \arg\max_{b=1,\ldots,B} \gamma(\alpha_b),
	\end{equation}
	where $B$ denotes the number of candidate angles and $\alpha_b=\alpha_{\min}+(b-1)(2\pi-\alpha_{\min})/B$, $b=1,\ldots,B$.
	In practice, the optimized folding angle can be implemented using a servo- or stepper-motor-driven hinge according to the estimated terminal geometry and dominant propagation directions.
	
	\section{Far-Field Performance Analysis}
	\label{sec:far_field_analysis}
	In this section, we specialize the general block-fading model to LoS propagation to characterize the element-number dependence of the received SNR under the far-field approximation and to quantify the gain contributed by folding. For element $(k,m_1,m_2)$, the angles relative to the local normal $\bm{n}_k$ are
	\begin{align}
		\psi_{\mathrm{t},k,m_1,m_2} &= \arccos\left( \frac{\bm{n}_k^{T}(\bm{q}_\mathrm{t} - \bm{r}_{k,m_1,m_2})}{\|\bm{q}_\mathrm{t} - \bm{r}_{k,m_1,m_2}\|} \right), \\
		\psi_{\mathrm{r},k,m_1,m_2} &= \arccos\left( \frac{\bm{n}_k^{T}(\bm{q}_\mathrm{r} - \bm{r}_{k,m_1,m_2})}{\|\bm{q}_\mathrm{r} - \bm{r}_{k,m_1,m_2}\|} \right).
	\end{align}
	We model the normalized power radiation pattern as $F(\psi)=\cos^\kappa(\psi)$ for $\psi\in[0,\pi/2]$ and $F(\psi)=0$ for $\psi>\pi/2$, where $\kappa\geq0$ denotes the directivity parameter. The corresponding LoS channel coefficients are
	\begin{align}
		&h_{\mathrm{t},k,m_1,m_2}(\alpha)  = \frac{\lambda\sqrt{F(\psi_{\mathrm{t},k,m_1,m_2})}}{4\pi \|\bm{q}_\mathrm{t} - \bm{r}_{k,m_1,m_2}\|} e^{-j\frac{2\pi}{\lambda} \|\bm{q}_\mathrm{t} - \bm{r}_{k,m_1,m_2}\|}, \\
		&h_{\mathrm{r},k,m_1,m_2}(\alpha) = \frac{\lambda\sqrt{F(\psi_{\mathrm{r},k,m_1,m_2})}}{4\pi \|\bm{q}_\mathrm{r} - \bm{r}_{k,m_1,m_2}\|} e^{-j\frac{2\pi}{\lambda} \|\bm{q}_\mathrm{r} - \bm{r}_{k,m_1,m_2}\|},
	\end{align}
	where $\lambda$ denotes the wavelength. Hence, an element contributes only when both terminals lie in its front half-space. Substituting the LoS coefficients into \eqref{eq:general_cascaded_channel} gives \looseness=-1 
	\begin{align}
		\begin{aligned}
			h_{k,m_1,m_2}(\alpha)
			& \! = \frac{\lambda^2 \sqrt{F(\psi_{\mathrm{t},k,m_1,m_2})F(\psi_{\mathrm{r},k,m_1,m_2})}}{(4\pi)^2 \|\bm{q}_\mathrm{t} - \bm{r}_{k,m_1,m_2}\| \|\bm{q}_\mathrm{r} - \bm{r}_{k,m_1,m_2}\|} \\
			&\! \times e^{-j\frac{2\pi}{\lambda}(\|\bm{q}_\mathrm{t} - \bm{r}_{k,m_1,m_2}\|+\|\bm{q}_\mathrm{r} - \bm{r}_{k,m_1,m_2}\|)}.
		\end{aligned}
		\label{eq:cascaded_channel}
	\end{align}
	
	Consider a finite RIS operating in the far-field regime, where the propagation distances and radiation patterns are approximately constant across the elements of each panel. Specifically, $\|\bm q_\ell-\bm r_{k,m_1,m_2}\|\approx \|\bm q_\ell\|$ and $F(\psi_{\ell,k,m_1,m_2})\approx F\!\left(\arccos\left(\bm n_k^T\bm q_\ell/\|\bm q_\ell\|\right)\right)$ for $\ell\in\{\mathrm{t},\mathrm{r}\}$. This approximation applies to array dimensions for which the terminal distances remain sufficiently large relative to the panel aperture. Thus, the magnitude of the cascaded channel associated with each element on panel $k$ becomes
	\begin{equation}
		\begin{aligned}
		|h_{k,m_1,m_2}(\alpha)|&\approx \frac{\lambda^2}{(4\pi)^2\|\bm q_{\mathrm{t}}\|\|\bm q_{\mathrm{r}}\|}\\
		&\quad\times\sqrt{\prod_{\ell\in\{\mathrm{t},\mathrm{r}\}}
		F\!\left(\arccos\left(\frac{\bm n_k^T\bm q_\ell}{\|\bm q_\ell\|}\right)\right)}.
		\end{aligned}
		\label{eq:far_field_element_gain}
	\end{equation}
	The optimal phases compensate for the propagation phases of all $2M_1M_2$ elements. Therefore, their magnitudes add coherently, and the resulting SNR is
	\begin{align}
		\begin{aligned}
		\gamma(\alpha)&\approx \frac{P\lambda^4M_1^2M_2^2}
		{\sigma^2(4\pi)^4\|\bm q_{\mathrm{t}}\|^2\|\bm q_{\mathrm{r}}\|^2}\\
		&\quad\times\left[\sum_{k=1}^{2}\sqrt{\prod_{\ell\in\{\mathrm{t},\mathrm{r}\}}
		F\!\left(\arccos\left(\frac{\bm n_k^T\bm q_\ell}{\|\bm q_\ell\|}\right)\right)}\right]^2.
		\end{aligned}
		\label{eq:snr_scaling}
	\end{align}
	For fixed terminal geometry and finite array dimensions satisfying the far-field condition, \eqref{eq:snr_scaling} separates the common coherent combining factor $M_1^2M_2^2$ from the geometry-dependent coefficient. The contribution of panel 1 is fixed, whereas that of panel 2 varies with $\alpha$ through $\bm n_2$. At $\alpha=\pi$, $\bm n_2=\bm n_1$, so the two panels provide identical far-field contributions. Folding reorients panel 2 to improve the combined transmitter-to-panel and panel-to-receiver directional response.
	
	\begin{figure}[t]
		\centering
		\includegraphics[width=0.46\textwidth]{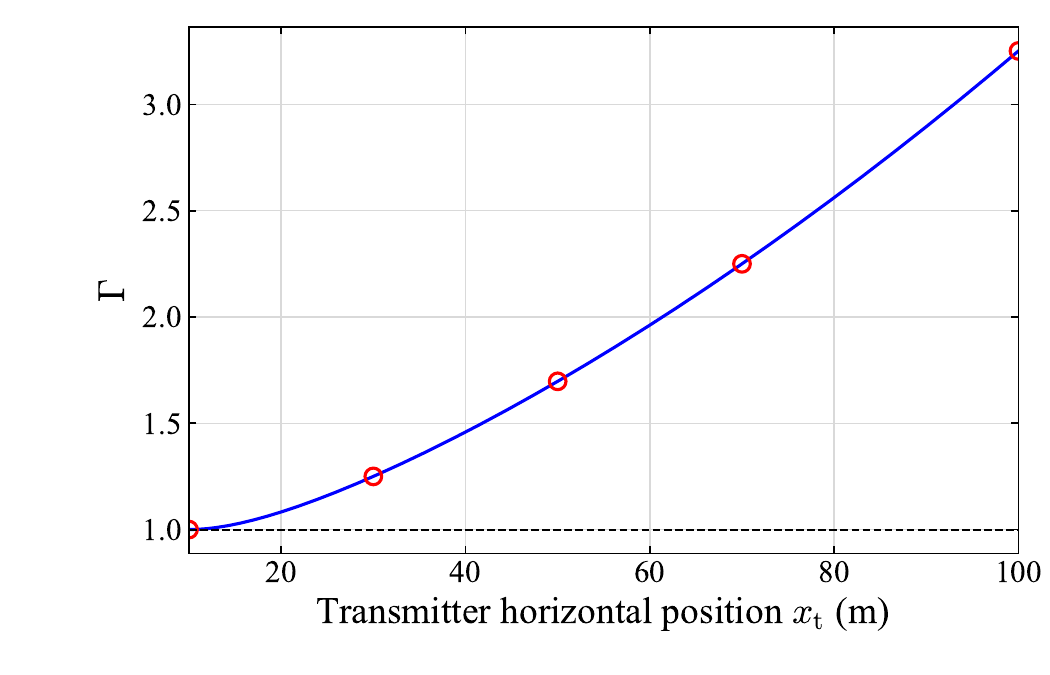}
		\caption{Far-field SNR gain of foldable RIS over planar RIS versus transmitter position.}
		\label{channel_gain_ratio_FRIS_PRIS}
		\vspace{-0.4cm}
	\end{figure}
	
	\begin{proposition} \label{proposition1}
		For any finite array size and channel realization, the optimized foldable RIS achieves an SNR no lower than that of the planar RIS. Under the far-field approximation, their SNR expressions contain the same coherent combining factor $M_1^2M_2^2$, while folding affects the geometry-dependent coefficient. \looseness=-1
	\end{proposition}
	
	\textit{Proof:} The planar RIS corresponds to the feasible foldable-RIS configuration $\alpha=\pi$. Hence, for any finite array size and channel realization, we have
	\begin{equation}
		\max_{\alpha\in[\alpha_{\min},2\pi)}\gamma(\alpha)\geq \gamma(\pi),
		\label{eq:dominance}
	\end{equation}
	which also implies the same ordering for the achievable rates. Furthermore, \eqref{eq:snr_scaling} shows that both architectures contain the common factor $M_1^2M_2^2$ when the far-field approximation is valid, whereas their geometry-dependent coefficients differ through the panel normals. This completes the proof of Proposition~\ref{proposition1}.
	
	Under the far-field approximation and for a nonzero planar-RIS channel, the SNR ratio between the optimized foldable RIS and the planar RIS is
	\begin{align}
		\begin{aligned}
		\Gamma
		&=\max_{\alpha\in[\alpha_{\min},2\pi)}\Bigg\{\\[-0.1cm]
		&\quad
		\left[\frac{\sum_{k=1}^{2}\sqrt{\prod_{\ell\in\{\mathrm{t},\mathrm{r}\}}
		F\!\left(\arccos\left(\frac{\bm n_k^T\bm q_\ell}{\|\bm q_\ell\|}\right)\right)}}
		{2\sqrt{\prod_{\ell\in\{\mathrm{t},\mathrm{r}\}}
		F\!\left(\arccos\left(\frac{\bm n_1^T\bm q_\ell}{\|\bm q_\ell\|}\right)\right)}}\right]^2\Bigg\}\geq 1.
		\end{aligned}
		\label{eq:G_definition}
	\end{align}
	The common coherent combining factor cancels in this ratio, leaving only the geometry-dependent directional responses. The inequality is strict if an admissible folded configuration provides a larger combined response than the planar configuration. At high SNR, the corresponding rate gain approaches $\log_2\Gamma$. For $\kappa=0$, the far-field directional responses are identical when both panels see the terminals, while the exact finite-aperture model can still capture folding gains caused by element-dependent propagation distances. For $\kappa>0$, panel reorientation can additionally provide a strict directional-gain improvement through the panel normals in \eqref{eq:snr_scaling}. \looseness=-1

	\begin{figure}[t]
		\centering
		\captionsetup[subfigure]{justification=centering,singlelinecheck=false}
		\begin{subfigure}[t]{\columnwidth}
			\centering
			\includegraphics[width=0.92\linewidth]{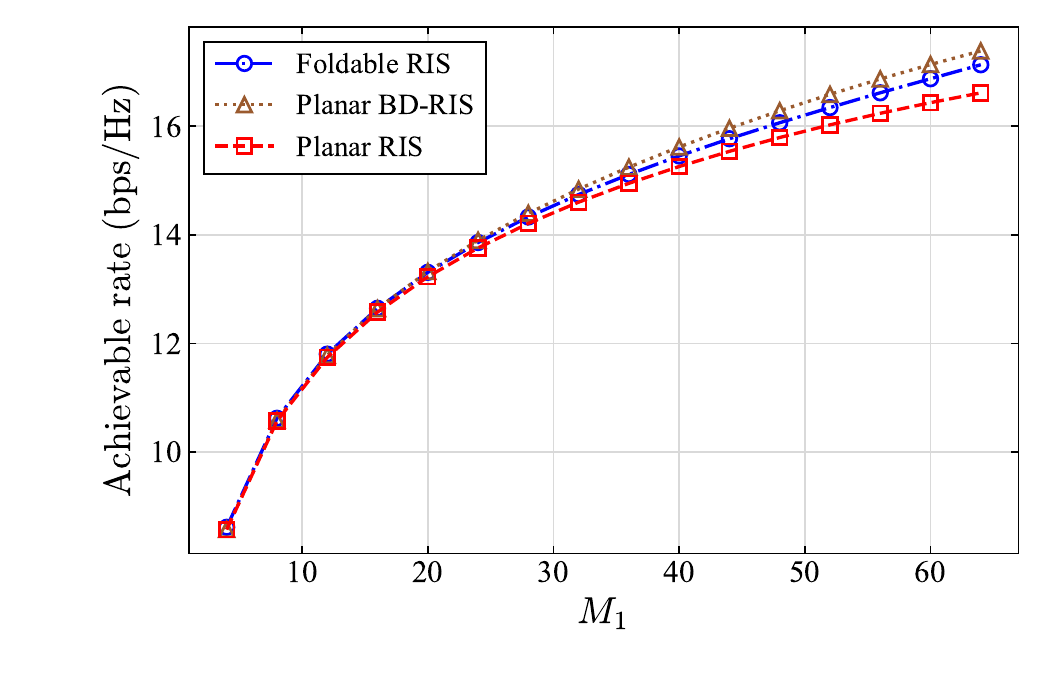}
			\caption{Rate versus $M_1$ with $M_2=8$.}
			\label{fig:M1}
		\end{subfigure}
		\begin{subfigure}[t]{\columnwidth}
			\centering
			\includegraphics[width=0.92\linewidth]{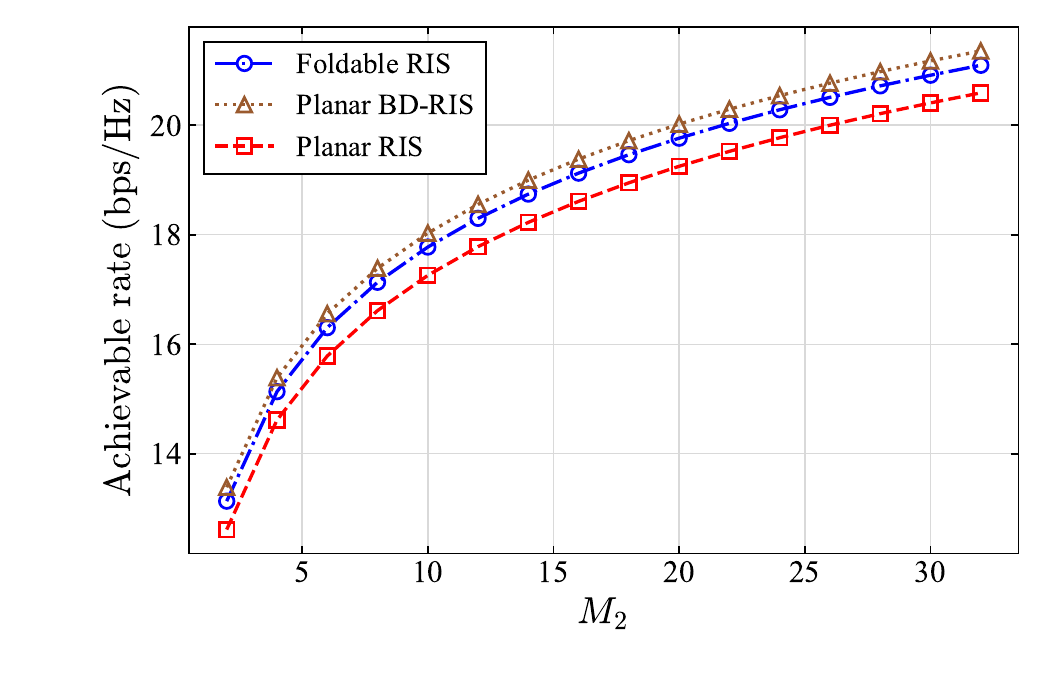}
			\caption{Rate versus $M_2$ with $M_1=64$.}
			\label{fig:M2}
		\end{subfigure}
		\caption{Achievable rate versus the numbers of elements along the two panel dimensions.}
		\label{fig:M_dimensions}
		\vspace{-0.2cm}
	\end{figure}
	
	To illustrate the geometry-dependent gain, Fig.~\ref{channel_gain_ratio_FRIS_PRIS} evaluates \eqref{eq:G_definition} for $\bm q_{\mathrm r}=[-5,0,5]^T$~m, $z_{\mathrm t}=10$~m, and $\kappa=2$. The ratio equals one near $x_{\mathrm t}=10$~m, where the planar orientation is already favorable, and then increases as the transmitter moves away from its broadside direction. In particular, it reaches approximately $1.70$ and $3.25$ at $x_{\mathrm t}=50$ and $100$~m, respectively. This trend shows that adapting the panel orientations to the terminal geometry improves the far-field SNR coefficient.
	
	\begin{figure}[t]
		\centering
		\captionsetup[subfigure]{justification=centering,singlelinecheck=false}
		\begin{subfigure}[t]{\columnwidth}
			\centering
			\includegraphics[width=0.92\linewidth]{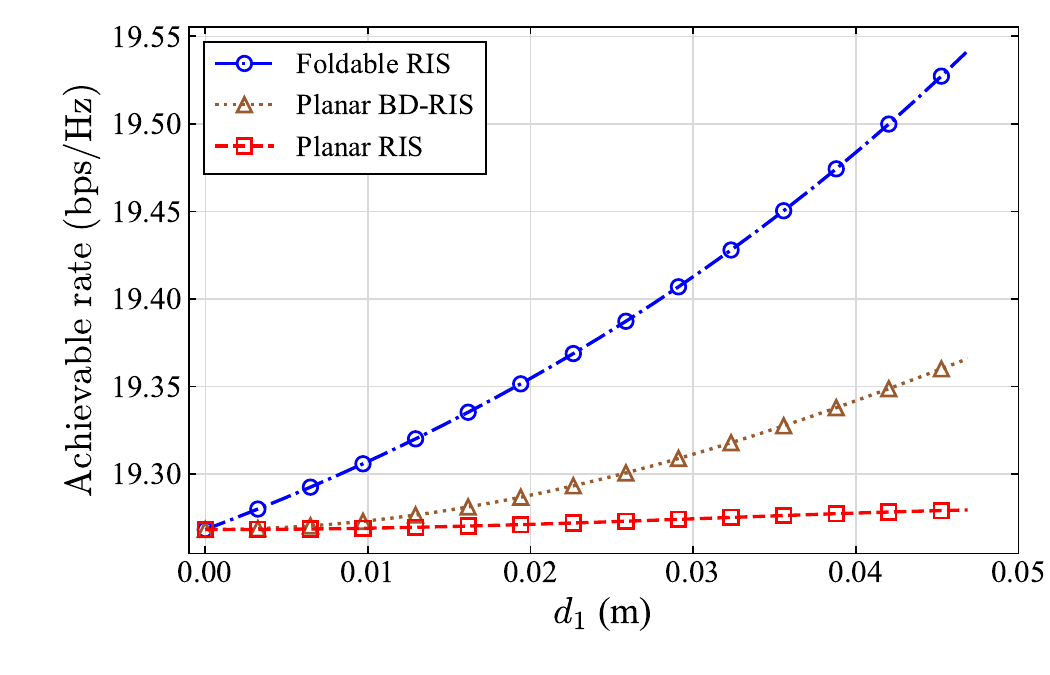}
			\caption{Rate versus the folding-direction inter-element spacing $d_1$.}
			\label{fig:d1}
		\end{subfigure}
		\begin{subfigure}[t]{\columnwidth}
			\centering
			\includegraphics[width=0.92\linewidth]{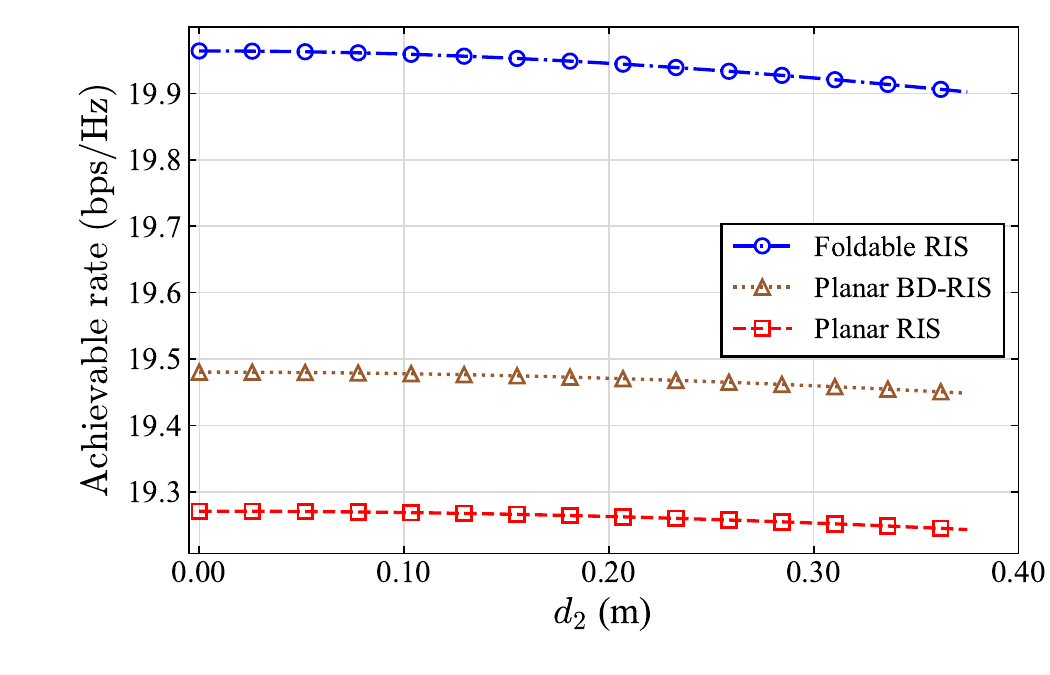}
			\caption{Rate versus the hinge-direction inter-element spacing $d_2$.}
			\label{fig:d2}
		\end{subfigure}
		\caption{Achievable rate versus the two RIS element spacings.}
		\label{fig:d_dimensions}
		\vspace{-0.2cm}
	\end{figure}
	
	\section{Numerical Results}\label{sec:numerical_results}
\begin{figure}[t]
		\centering
		\includegraphics[width=0.46\textwidth]{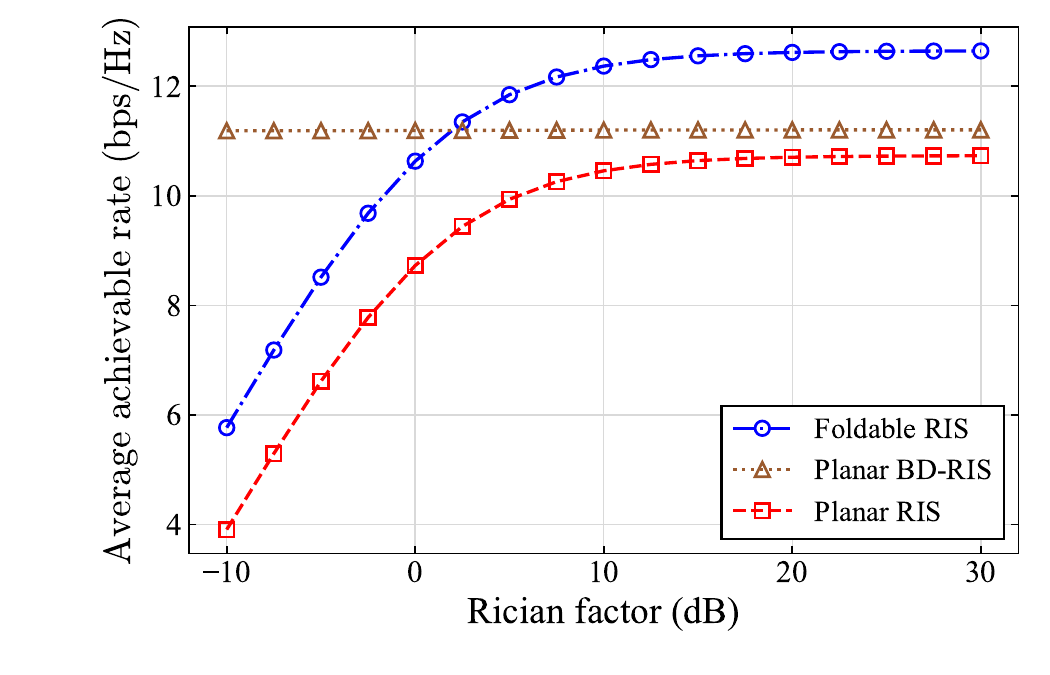}
		\caption{Average achievable rate versus the Rician factor.}
		\label{fig:rician_factor}
		\vspace{-0.2cm}
	\end{figure}

	In this section, we evaluate the performance of the proposed algorithm via numerical results. Except for Fig.~\ref{fig:rician_factor}, we adopt the LoS channel model in Section~\ref{sec:far_field_analysis} and set $\bm q_\mathrm{t}=[15,0,10]^T$~m, $\bm q_\mathrm{r}=[-5,0,5]^T$~m, $P=30$~dBm, $\sigma^2=-90$~dBm, $\alpha_{\min}=\pi/12$, and $B=100$. Unless otherwise stated, the remaining parameters are $f=2.4$~GHz, $d_1=0.078125$~m, $d_2=0.0625$~m, $M_1=64$, $M_2=8$, and $\kappa=2$. In addition to the foldable RIS and planar RIS with diagonal scattering matrices, we consider a fully-connected planar BD-RIS benchmark with $\alpha=\pi$. Let $\bm h_\mathrm{t}(\pi)$ and $\bm h_\mathrm{r}(\pi)$ collect the transmitter-RIS and RIS-receiver channel coefficients, respectively. Its reciprocal lossless scattering matrix is full, symmetric, and unitary, yielding the channel magnitude $\lVert\bm h_\mathrm{t}(\pi)\rVert_2\lVert\bm h_\mathrm{r}(\pi)\rVert_2$.
	
	As shown in Fig.~\ref{fig:M_dimensions}, all schemes achieve higher rates as either array dimension increases, since the element spacings are fixed and the enlarged aperture provides more coherently combined reflected paths. The planar BD-RIS benefits from its fully-connected scattering matrix, whereas foldable RIS gains from geometric reconfiguration, and both consistently outperform planar RIS. \looseness=-1
	
	In Fig.~\ref{fig:d_dimensions}, we examine the effects of the two inter-element spacings with $M_1=64$, $M_2=8$, and $\kappa=0$. In Fig.~\ref{fig:d1}, foldable RIS and planar RIS coincide at $d_1=0$ because the elements collapse onto the hinge and folding provides no geometric aperture. As $d_1$ increases, the growing separation between their curves demonstrates that a larger folding-direction aperture provides more room for geometric adaptation. By contrast, Fig.~\ref{fig:d2} shows a mild rate decrease with $d_2$. Since both terminals lie at $y=0$, increasing the spacing along the hinge increases the element-to-terminal distances without changing the panel orientations. These results indicate that the folding-direction spacing governs the folding gain, whereas the hinge-direction spacing mainly affects the propagation loss.
	
\begin{figure}[t]
		\centering
		\includegraphics[width=0.46\textwidth]{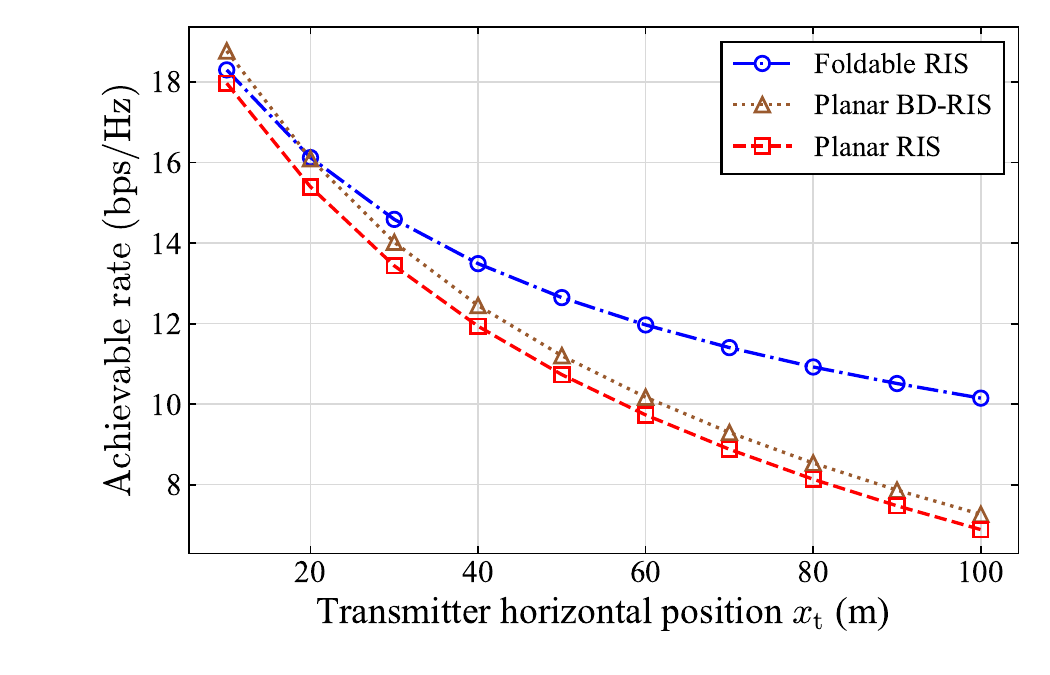}
		\caption{Achievable rate versus the transmitter horizontal position.}
		\label{fig: X}
		\vspace{-0.1cm}
	\end{figure}

	We next investigate the effect of the transmitter position in Fig.~\ref{fig: X}, where $x_\mathrm{t}$ varies from $10$ to $100$~m. All rates decrease because of the increasing transmitter-RIS path loss. Nevertheless, the advantage of foldable RIS becomes more pronounced as the transmitter moves away from the broadside direction, since the second panel can be reoriented to maintain a stronger directional gain. Although planar BD-RIS improves the planar configuration through inter-element coupling, it cannot fully compensate for the unfavorable orientation of the fixed planar aperture. \looseness=-1
	
\begin{figure}[t]
		\centering
		\includegraphics[width=0.46\textwidth]{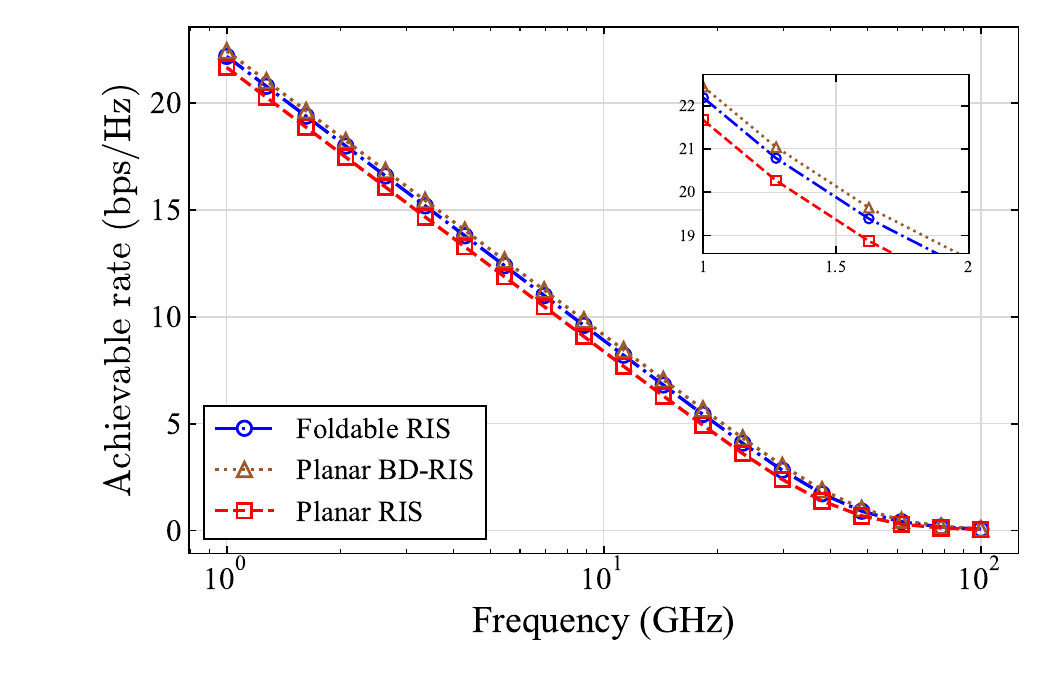}
		\caption{Achievable rate versus the carrier frequency.}
		\label{fig: G}
		\vspace{-0.2cm}
	\end{figure}

	Fig.~\ref{fig: G} illustrates the effect of the carrier frequency over $f\in[10^0,10^2]$~GHz. The achievable rates decrease with $f$ because the cascaded free-space channel gain scales with the wavelength. As the received SNR enters the low-SNR regime, the absolute gains offered by folding and inter-element coupling gradually diminish, and all curves approach zero. Nevertheless, foldable RIS and planar BD-RIS consistently outperform planar RIS, confirming the benefits of geometric and scattering-matrix reconfiguration under different carrier frequencies.
	
	In Fig.~\ref{fig:rician_factor}, we consider Rician channels for $x_\mathrm{t}=50$~m. The folding angle and phase shifts of the diagonal RISs are designed solely from the LoS components and fixed over $100$ independent channel realizations. As the Rician factor increases, their rates improve and approach the LoS limits because the deterministic geometric response becomes dominant. Foldable RIS consistently outperforms planar RIS, showing that geometric reconfiguration remains effective without instantaneous scattered-channel information. The ideal planar BD-RIS benchmark remains nearly unchanged because the normalized average channel power is preserved and the diffuse components are averaged over a large number of RIS elements; it performs better at low Rician factors, whereas foldable RIS becomes superior when the LoS component is sufficiently strong.
	
	\section{Conclusions} \label{sec:conclusion}
	This letter proposed a foldable RIS architecture whose folding angle provides a mechanical degree of freedom in addition to phase control. We established a general quasi-static block-fading channel model and developed a joint folding-angle and phase-shift optimization algorithm. Under LoS propagation, the far-field performance analysis separated the coherent combining factor from the geometry-dependent gain. Since the planar RIS corresponds to the feasible foldable RIS configuration $\alpha=\pi$, the optimized foldable RIS is guaranteed to perform no worse for any finite array size and typically achieves a higher channel gain through geometric reconfiguration. Numerical results demonstrated the gains from folding under different apertures, distances, frequencies, and channel conditions, including comparisons with a fully-connected planar BD-RIS benchmark.
	
	\bibliographystyle{IEEEtran}
	\bibliography{reference}
	
\end{document}